\documentclass[journal]{IEEEtran}

\usepackage{cite}
\usepackage{graphicx}
\usepackage{url}
\usepackage[table]{xcolor}
\usepackage{booktabs}
\usepackage{array}
\usepackage{makecell}
\usepackage{xcolor}
\usepackage{tikz}
\usetikzlibrary{arrows.meta}
\definecolor{stepblue}{HTML}{2F3DB5}
\definecolor{gorange}{HTML}{B45309}
\definecolor{layfill}{HTML}{F1F1EF}
\definecolor{coordfill}{HTML}{E6ECFA}
\definecolor{coordedge}{HTML}{7F93C9}
\definecolor{dtfill}{HTML}{EFEEFC}
\definecolor{dtedge}{HTML}{A9A6DD}
\definecolor{asfill}{HTML}{FDF1E4}
\definecolor{asedge}{HTML}{D2AE8A}
\definecolor{orfill}{HTML}{FAD7A8}
\definecolor{oredge}{HTML}{D98A3D}
\newcommand{\sn}[1]{\textbf{\textcolor{stepblue}{#1}}}
\newcommand{\gt}[1]{\textcolor{gorange}{\textbf{\textit{#1}}}}

\usepackage{tikz}
\usetikzlibrary{arrows.meta,positioning,fit,backgrounds}

\DeclareRobustCommand{\hbfull}{\tikz[baseline=-0.6ex]\fill (0,0) circle (0.55ex);}
\DeclareRobustCommand{\hbhalf}{\tikz[baseline=-0.6ex]{\draw (0,0) circle (0.55ex); \fill (0,0) -- (90:0.55ex) arc (90:270:0.55ex) -- cycle;}}
\DeclareRobustCommand{\hbnone}{\tikz[baseline=-0.6ex]\draw (0,0) circle (0.55ex);}
\newcommand{\R}[1]{\textbf{#1}}
\begin{document}

\title{Concise by Design: Right-Sizing Agent Communication Networks}

\author{Carolina~Fortuna, Ibrahim~Azouze, Mihael Mohor\v{c}i\v{c}, Christos~Tranoris, Josep~Mangues-Bafalluy, Katerina~Koutlia, and Bla\v{z}~Bertalani\v{c} %
\thanks{C. Fortuna, I. Azouze, M. Mohorcic and B. Bertalani\v{c} are with the Department of Communication Systems, Jo\v{z}ef Stefan Institute (JSI), Ljubljana, Slovenia (e-mail: carolina.fortuna@ijs.si; ibrahim.azouze@ijs.si; blaz.bertalanic@ijs.si; mihael.mohorcic@ijs.si).}%
\thanks{C. Tranoris is with NetonomIQ, Patras, Greece (e-mail: ctranoris@netonomiq.com).}
\thanks{J. Mangues-Bafalluy and K. Koutlia are with the Centre Tecnol\`ogic de Telecomunicacions de Catalunya (CTTC/CERCA), Barcelona, Spain (e-mail: josep.mangues@cttc.cat; kkoutlia@cttc.cat).}%
}

\maketitle

\begin{abstract}
Agents based on large language models (LLMs) are increasingly employed in network operations to translate operator intents into actions, diagnose faults, and coordinate across technological domains. When several agents cooperate, they form an agent communication network (ACN) in which, as in human teams, the benefit of collaboration must exceed the cost of coordination, requiring an answer to why, what, and how such agents should communicate. To this end we propose a reference agent runtime architecture comprised of agent services, a model layer, an agent layer and a coordination layer of nested agent groups, complemented by a cross-cutting assurance plane, and we relate it to emerging standards from O-RAN, IETF, and ETSI. Based on experiments with teams of up to 30 agents and drawing on social-psychology findings on group performance, we derive six ACN design guidelines. Agents should communicate to revise rather than to replicate, pass decisions rather than transcripts, and be organized in small nested groups, because processing peers’ messages dominates the energy cost while accuracy saturates as teams grow. Measurements on network-configuration tasks confirm the guidelines: five redundant agents double the GPU energy consumption per task without improving conflict detection, whereas partitioning large requirement sets across bounded workers improves specification translation accuracy at half the energy cost.
\end{abstract}

\section{Introduction}

Network operations are increasingly supported by agents based on large language models (LLMs) that translate natural-language intents into configurations, explain alarms, and coordinate actions across radio, transport, and core network domains~\cite{tranoris2026agentic}. A single agent may not be sufficient for complex network operation workflows,  where multiple agents can be incorporated into a unified framework to contribute to a common objective, such as network fault diagnosis ~\cite{long2025survey}. Together with the human operators that issue intents and receive escalations, these agents constitute an \emph{agent communication network} (ACN), i.e. a set of autonomous entities that exchange messages in order to reach joint decisions.


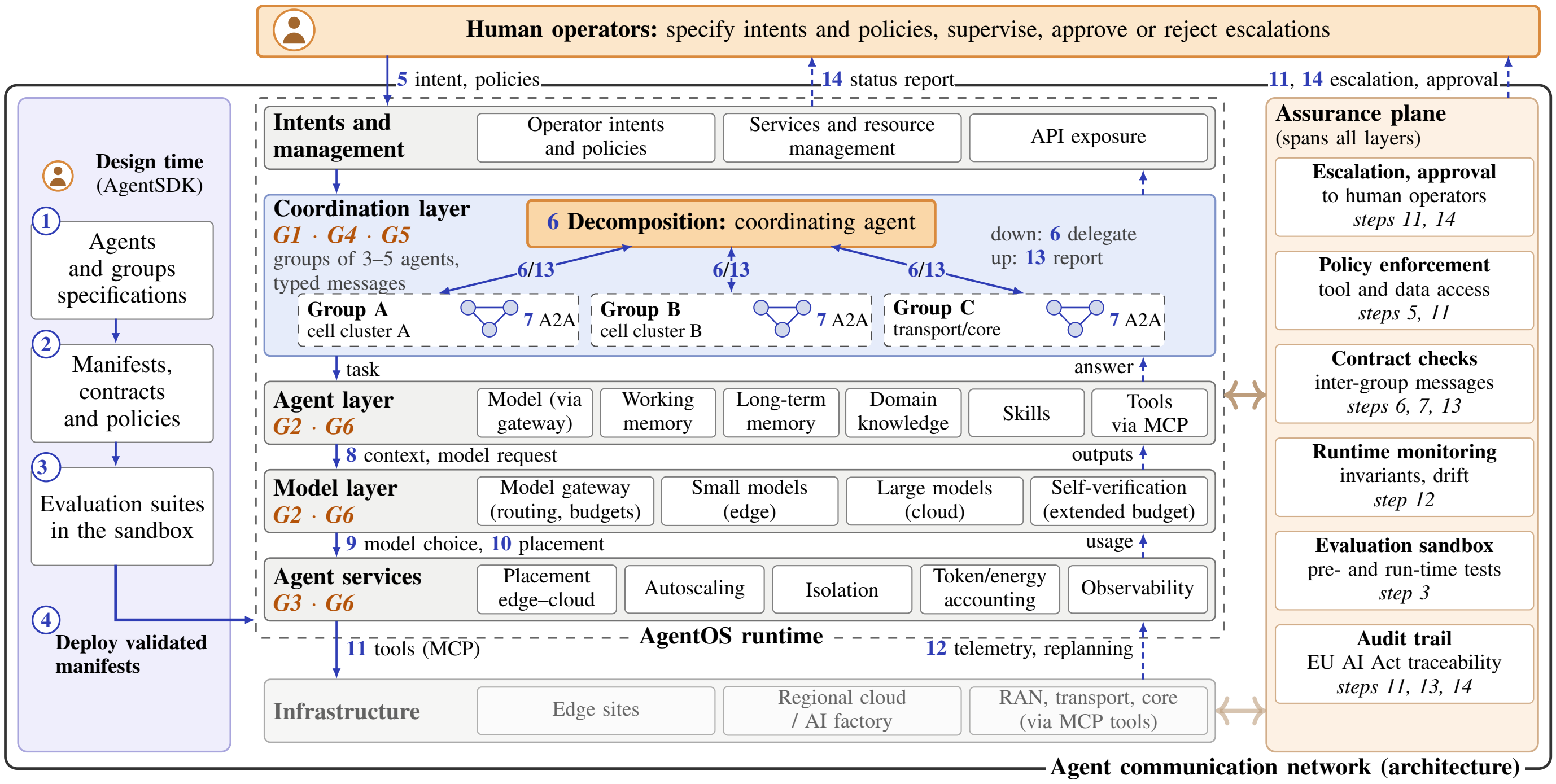
\begin{figure*}[!t]
\centering
\hyphenpenalty=10000 \exhyphenpenalty=10000
\def\gt#1{\textcolor{gorange}{\textbf{\textit{#1}}}}
\def\cb#1#2#3#4{\node[bx, font=\scriptsize, inner sep=1pt, anchor=west, minimum height=0.56cm, minimum width=#3cm, text width={\dimexpr#3cm-3pt\relax}] at (#1,#2) {#4};}
\def\person#1#2#3{\begin{scope}[shift={(#1,#2)},scale=#3]
  \draw[draw=oredge, fill=white, line width=0.7pt] (0,0) circle (0.24);
  \fill[oredge!75!black] (0,0.085) circle (0.07);
  \fill[oredge!75!black] (-0.13,-0.16) arc (180:0:0.13) -- cycle;
\end{scope}}
\resizebox{\textwidth}{!}{%
\begin{tikzpicture}[
  x=1cm,y=1cm,
  every node/.style={font=\footnotesize},
  lay/.style={draw=black!55, fill=layfill, rounded corners=2pt, line width=0.5pt},
  bx/.style={draw=black!50, fill=white, rounded corners=1.5pt, line width=0.4pt, align=center},
  stp/.style={-{Latex[length=1.3mm,width=1mm]}, draw=stepblue, line width=0.7pt},
  stpd/.style={-{Latex[length=1.3mm,width=1mm]}, draw=stepblue, line width=0.7pt, dash pattern=on 2pt off 1.5pt},
  stpb/.style={{Latex[length=1.3mm,width=1mm]}-{Latex[length=1.3mm,width=1mm]}, draw=stepblue, line width=0.7pt},
  lab/.style={fill=white, inner sep=0.2pt, font=\scriptsize},
  lt/.style={anchor=west, text width=2.25cm, inner sep=0pt, align=left}
]
\node[draw=oredge, fill=orfill!60, line width=0.9pt, rounded corners=2pt, minimum width=15.1cm, minimum height=0.6cm, anchor=north west] at (2.95,0) {\textbf{Human operators:} specify intents and policies, supervise, approve or reject escalations};
\person{3.4}{-0.3}{1}
\draw[draw=black!80, line width=0.9pt, rounded corners=4pt] (0,-0.95) rectangle (18.2,-9.0);
\node[anchor=east, fill=white, inner sep=1.5pt] at (17.9,-9.0) {\textbf{Agent communication network (architecture)}};
\draw[dashed, draw=black!60, line width=0.6pt, rounded corners=2pt] (2.95,-1.1) rectangle (14.35,-7.46);
\node[anchor=center, fill=white, inner sep=1.5pt] at (8.55,-7.46) {\textbf{AgentOS runtime}};
\foreach \yy in {-1.20,-4.44,-5.48,-6.52}{\draw[lay] (3.05,\yy) rectangle (14.25,{\yy-0.74});}
\draw[draw=coordedge, fill=coordfill, rounded corners=2pt, line width=0.6pt] (3.05,-2.24) rectangle (14.25,-4.14);
\node[lt] at (3.15,-1.57) {\textbf{Intents and management}};
\node[lt] at (3.15,-4.81) {\textbf{Agent layer}\\ \gt{G2 $\cdot$ G6}};
\node[lt] at (3.15,-5.85) {\textbf{Model layer}\\ \gt{G2 $\cdot$ G6}};
\node[lt] at (3.15,-6.89) {\textbf{Agent services}\\ \gt{G3 $\cdot$ G6}};
\cb{5.55}{-1.57}{2.8}{Operator intents and policies}
\cb{8.45}{-1.57}{2.8}{Services and resource management}
\cb{11.35}{-1.57}{2.8}{API exposure}
\cb{5.55}{-4.81}{1.36}{Model (via gateway)}
\cb{7.00}{-4.81}{1.36}{Working memory}
\cb{8.45}{-4.81}{1.36}{Long-term memory}
\cb{9.89}{-4.81}{1.36}{Domain knowledge}
\cb{11.34}{-4.81}{1.36}{Skills}
\cb{12.79}{-4.81}{1.36}{Tools via MCP}
\cb{5.55}{-5.85}{2.08}{Model gateway (routing, budgets)}
\cb{7.72}{-5.85}{2.08}{Small models (edge)}
\cb{9.90}{-5.85}{2.08}{Large models (cloud)}
\cb{12.07}{-5.85}{2.08}{Self-verification (extended budget)}
\cb{5.55}{-6.89}{1.64}{Placement edge--cloud}
\cb{7.29}{-6.89}{1.64}{Autoscaling}
\cb{9.03}{-6.89}{1.64}{Isolation}
\cb{10.77}{-6.89}{1.64}{Token/energy accounting}
\cb{12.51}{-6.89}{1.64}{Observability}
\begin{scope}[opacity=0.6]
  \draw[lay] (3.05,-7.95) rectangle (14.25,-8.69);
  \node[lt] at (3.15,-8.32) {\textbf{Infrastructure}};
  \cb{5.55}{-8.32}{2.8}{Edge sites}
  \cb{8.45}{-8.32}{2.8}{Regional cloud / AI factory}
  \cb{11.35}{-8.32}{2.8}{RAN, transport, core (via MCP tools)}
\end{scope}
\node[anchor=north west, inner sep=0pt] at (3.15,-2.29) {\textbf{Coordination layer}};
\node[anchor=north west, inner sep=0pt] at (3.15,-2.61) {\gt{G1 $\cdot$ G4 $\cdot$ G5}};
\node[anchor=north west, font=\scriptsize, text=black!75, align=left, inner sep=0pt] at (3.15,-2.90) {groups of 3--5 agents,\\ typed messages};
\node[anchor=north west, font=\scriptsize, text=black!75, align=left, inner sep=0pt] at (11.6,-2.60) {down: \sn{6} delegate\\ up: \sn{13} report};
\node[bx, fill=orfill, draw=oredge, line width=0.9pt, minimum width=4.8cm, minimum height=0.55cm, anchor=north] at (8.55,-2.29) {\sn{6} \textbf{Decomposition:} coordinating agent};
\foreach \gx/\gn/\gl in {5.1/A/{cell cluster A}, 8.55/B/{cell cluster B}, 12.0/C/{transport/core}}{
  \node[bx, dashed, draw=black!70, minimum width=3.3cm, minimum height=0.62cm, anchor=north] at (\gx,-3.40) {};
  \node[anchor=west, inner sep=0pt, align=left, font=\scriptsize] at ({\gx-1.55},-3.71) {\textbf{Group \gn}\\[-1pt]{\fontsize{6.5}{7}\selectfont \gl}};
  \coordinate (a1) at ({\gx+0.35},-3.57);
  \coordinate (a2) at ({\gx+0.85},-3.57);
  \coordinate (a3) at ({\gx+0.60},-3.83);
  \draw[stepblue, line width=0.5pt] (a1) -- (a2) -- (a3) -- cycle;
  \foreach \c in {a1,a2,a3}{\node[circle, draw=stepblue, fill=coordedge!35, line width=0.4pt, inner sep=0pt, minimum size=0.17cm] at (\c) {};}
  \node[anchor=west, inner sep=0pt, font=\fontsize{6.5}{7}\selectfont] at ({\gx+1.0},-3.71) {\sn{7} A2A};
}
\draw[stpb] (7.4,-2.84) -- (5.1,-3.40) node[midway, lab, fill=coordfill] {\sn{6}/\sn{13}};
\draw[stpb] (8.55,-2.84) -- (8.55,-3.40) node[midway, lab, fill=coordfill] {\sn{6}/\sn{13}};
\draw[stpb] (9.7,-2.84) -- (12.0,-3.40) node[midway, lab, fill=coordfill] {\sn{6}/\sn{13}};

\draw[draw=dtedge, fill=dtfill, rounded corners=3pt,
      line width=0.6pt] (0.15,-1.1) rectangle (2.65,-8.8);

\node[anchor=north, align=center, font=\scriptsize, inner sep=0pt]
at (1.7,-1.75) {\textbf{Design time}\\ (AgentSDK)};

\person{0.62}{-2.02}{0.72}

\foreach \yy/\tx/\k in {
  -2.55/{Agents and groups specifications}/1,
  -4.00/{Manifests, contracts and policies}/2,
  -5.45/{Evaluation suites in the sandbox}/3
}{
  \node[bx, inner sep=2pt, text width=2.0cm,
        minimum height=1.15cm, anchor=north west]
  at (0.3,\yy) {\tx};

  \node[circle, draw=stepblue, fill=white,
        line width=0.6pt, inner sep=0.6pt,
        minimum size=0.32cm, font=\scriptsize]
  at (0.48,\yy) {\sn{\k}};
}

\node[circle, draw=stepblue, fill=white,
      line width=0.6pt, inner sep=0.6pt,
      minimum size=0.32cm, font=\scriptsize]
at (0.48,-7.25) {\sn{4}};

\node[anchor=west, align=left, font=\scriptsize,
      text width=1.85cm, inner sep=1pt]
at (0.55,-7.65) {\textbf{Deploy validated manifests}};

\draw[stp] (1.3,-3.70) -- (1.3,-4.00);
\draw[stp] (1.3,-5.15) -- (1.3,-5.45);

\draw[stp, line width=1pt]
(1.3,-6.60) -- (1.3,-7.25)
-- (2.95,-7.25);

\draw[draw=asedge, fill=asfill, rounded corners=3pt, line width=0.6pt] (14.85,-1.1) rectangle (18.05,-8.8);
\node[anchor=north west, align=left, inner sep=0pt] at (14.95,-1.17) {\textbf{Assurance plane}\\[-1pt]{\scriptsize (spans all layers)}};
\foreach \i/\a/\b/\s in {0/{Escalation, approval}/{to human operators}/{steps 11, 14}, 1/{Policy enforcement}/{tool and data access}/{steps 5, 11}, 2/{Contract checks}/{inter-group messages}/{steps 6, 7, 13}, 3/{Runtime monitoring}/{invariants, drift}/{step 12}, 4/{Evaluation sandbox}/{pre- and run-time tests}/{step 3}, 5/{Audit trail}/{EU AI Act traceability}/{steps 11, 13, 14}}{
  \node[bx, draw=asedge, inner sep=2pt, text width=2.9cm, minimum height=0.85cm, anchor=north west, font=\scriptsize] at (14.95,{-1.8-1.1*\i}) {\textbf{\a}\\ \b\\ \textit{\s}};
}
\draw[<->, line width=1.4pt, asedge!90!black] (14.35,-4.6) -- (14.85,-4.6);
\draw[<->, line width=1.4pt, asedge!90!black, opacity=0.6] (14.25,-8.32) -- (14.85,-8.32);
\draw[stp] (4.5,-0.6) -- (4.5,-1.2);
\node[lab, anchor=west] at (4.6,-0.9) {\sn{5} intent, policies};
\draw[stpd] (9.5,-1.2) -- (9.5,-0.6);
\node[lab, anchor=west] at (9.6,-0.9) {\sn{14} status report};
\draw[stpd] (17.7,-1.1) -- (17.7,-0.6);
\node[lab, anchor=east] at (17.6,-0.9) {\sn{11}, \sn{14} escalation, approval};
\foreach \a/\b in {-1.94/-2.24, -4.14/-4.44, -5.18/-5.48, -6.22/-6.52, -7.26/-7.95}{
  \draw[stp] (3.9,\a) -- (3.9,\b);
  \draw[stpd] (13.4,\b) -- (13.4,\a);
}
\node[lab, anchor=west] at (4.0,-4.29) {task};
\node[lab, anchor=east] at (13.3,-4.29) {answer};
\node[lab, anchor=west] at (4.0,-5.33) {\sn{8} context, model request};
\node[lab, anchor=east] at (13.3,-5.33) {outputs};
\node[lab, anchor=west] at (4.0,-6.37) {\sn{9} model choice, \sn{10} placement};
\node[lab, anchor=east] at (13.3,-6.37) {usage};
\node[lab, anchor=west] at (4.0,-7.60) {\sn{11} tools (MCP)};
\node[lab, anchor=east] at (13.3,-7.60) {\sn{12} telemetry, replanning};
\end{tikzpicture}}
\caption{Reference architecture for ACNs and its collaboration with human operators. G1--G6 refer to the guidelines derived in Section~\ref{sec:guidelines}.}
\label{fig:arch}
\end{figure*}

Inter-agent communication has a computational cost that falls on the receiving/listening agent. Every message that an agent emits becomes input that receiving agents must process. In an all-to-all team of $n$ agents, each agent processes the messages of the other $n-1$ members, so that the volume of processed messages grows quadratically with team size. Following the intellicise paradigm, which seeks communication that is both intelligent and concise~\cite{zhang2022intellicise}, we organize the ACN design problem around three questions: why should agents communicate, what should they communicate, and how should they be organized to communicate.

The problem has a long-standing counterpart in human groups. Ringelmann observed that the output per member of a group decreases as the group grows, Ingham et al. confirmed this process loss and attributed it to coordination and motivation losses~\cite{ingham1974ringelmann}. Steiner showed that whether a group realizes its potential depends on the structure of its task, in particular on whether the task can be divided among members and on the rule by which member contributions are combined~\cite{steiner1972group}. Human organizations contain such losses by nesting small teams into departments and divisions that communicate through reports rather than all-to-all, a structure that Koestler termed a holarchy~\cite{koestler1967ghost}. Teams of LLM agents exhibit analogous process losses~\cite{bertalanic2026ringelmann}, which motivates organization of intelligent agents so that coordination costs remain bounded.

Existing building blocks for engineering agent communication networks address only parts of this problem. Multi-agent developer frameworks  facilitate the composition of agents and conversation patterns but leave sizing and placement to the developer. The Model Context Protocol (MCP) and the Agent2Agent (A2A) protocol  standardize how agents access tools and each other, but not how much and what they should communicate. Network automation architectures such as O-RAN~\cite{oran2024oad} and ETSI Zero-touch network and Service Management (ZSM)~\cite{etsi2019zsm002} define control loops, timescales, and management domains, but do not specify the internal structure of the decision logic within a loop which they treat as a black box..

This article provides three contributions. First, it proposes a reference architecture for agent communication networks in network operations (Fig.~\ref{fig:arch}), in which agents are organized in nested groups and model size, group size, and communication volume are explicit and controllable. Second, it derives six ACN design guidelines on why, what, and how agents should communicate from more than 61 million agent responses and quantifies their implications for accuracy, communication volume, and energy consumption as well as for human oversight, since passing concise decisions rather than transcripts lets operators supervise by exception. Third, it validates two predictions derived from the guidelines on network-configuration tasks, with directly measured GPU energy consumption and explicit falsification criteria. The article concludes with open research challenges.

\section{Requirements of ACN Operations}

With respect to its operations we state five requirements for reference ACN architecture, R1--R5, each with a criterion for its verification.

\textbf{R1: Timescales.} O-RAN distinguishes real-time control below 10~ms, near-real-time control between 10~ms and 1~s in the near-real-time RAN intelligent controller (RIC), and non-real-time control above 1~s in the non-real-time RIC and the service management and orchestration (SMO) framework~\cite{oran2024oad}. Since LLM inference requires hundreds of milliseconds to seconds per generation, LLM-based agents are currently confined to the non-real-time RIC, the SMO, and ZSM management domains. R1 is satisfied if every multi-round agent interaction completes within the period of its hosting control loop, also referred to as latency budget.

\textbf{R2: Heterogeneous resources.} Network sites may differ substantially in compute and memory capacity. A model with 7--8 billion parameters fits in a single edge accelerator, whereas a 70-billion-parameter model requires approximately 35~GB of accelerator memory even when quantized to 4 bits. An architecture must therefore determine where each agent executes and which model it employs. R2 is satisfied if the weights and agent contexts assigned to each accelerator fit its memory.

\textbf{R3: Communication energy budget.} The cost of an inter-agent message is incurred predominantly at the receiver rather than in transport: conveying inter-agent messages over radio access, metro, or optical links contributes less than 0.25\% of the total workflow energy consumption, whereas message processing and inference in the received model dominates the energy costs~\cite{fortuna2026where}. Message processing at the receiving agent also adds latency. Consequently, a configuration that is accurate but communication-intensive may be infeasible at the edge even when link capacity is ample. R3 is satisfied if the input tokens exchanged per decision are bounded by configuration and accounted per agent and group.

\textbf{R4: Assurance and human oversight.} An erroneous ACN action may degrade network service for thousands of users. Agent actions must therefore be constrained by policies, verified against expected behavior, and logged so that responsibility can be traced, as also required by the EU Artificial Intelligence Act for high-risk systems~\cite{euaiact2024}. Human operators may be themselves nodes of the agent communication network: they issue intents and receive escalations. R4 is satisfied if every action is checked against a policy before execution, logged together with the messages that led to it, and escalated to a human operator when it exceeds the mandate of the agent's group.

\textbf{R5: Interoperability.} Agents must access network functions through standard interfaces and cooperate with agents from other vendors. MCP  for tool access and A2A for inter-agent interaction are emerging as de facto standards. R5 is satisfied if agents use them exclusively, with messages typed by standardized information models.

\section{A Reference Architecture for ACNs}
\textbf{Architecture} Fig.~\ref{fig:arch} depicts the proposed reference architecture. It separates design time from run time and organizes the run-time system into  layers, situated between the network management systems above and the infrastructure below, together with a cross-cutting assurance plane. Each component described below is annotated with the requirements it addresses, and Table~\ref{tab:positioning} summarizes the mapping.

\emph{Design time.} Developers declare agents and groups together in a manifest
together  with their models, tools, knowledge sources, and message contracts using standard interfaces and typed message schemas \R{(R5)}, and with
machine-checkable contracts and policies \R{(R4)}, accompanied by an evaluation suite. We refer to this design-time toolchain as AgentSDK. Validated manifests are onboarded to the run-time system and instantiated there as agents, analogously to the onboarding and the instantiation of virtual network functions in ETSI NFV.
  
\emph{Coordination layer.} Agents form nested groups, each characterized by a coordination pattern, a size limit, a per-round communication budget \R{(R3)}, and a round limit derived from the period of the hosting control loop \R{(R1)}. Following Koestler~\cite{koestler1967ghost}, each group is simultaneously an autonomous whole and a part of a larger one: it delegates downward and reports upward through typed A2A summaries \R{(R5)}. Nesting thereby bounds the size of each communication while preserving network-wide coverage.

\emph{Agent layer.} This layer instantiates and supervises agents from the validated manifests. An agent combines a model, working and long-term memory, domain knowledge (e.g., 3GPP and O-RAN), reusable skills, and tools accessed through MCP \R{(R5)}, such as key performance indicator (KPI) queries, configuration interfaces, or a network digital twin~\cite {etsi_zsm_022_2026}.

\emph{Model layer.} This layer supplies and maintains the models of different sizes that agents use, versioning them and retraining them when the assurance
plane reports drift \R{(R4)}. It exposes their memory footprints so that weights fit the accelerator they are assigned to \R{(R2)}, and serves them through a gateway that routes each request to a small model, larger model or to the same with an extended budget, within the latency budget of the calling loop \R{(R1)}.
 
\emph{Agent services.} Agent services Place agents and models on edge nodes, regional data centers, or the cloud \R{(R2)}, co-locates the members of a group on a shared serving instance so that their generations are batched (Section~\ref{sec:case}), scales replicas with changing load, isolates agents from each other, and accounts for tokens, compute, and energy consumption per agent and per group \R{(R3)}. This accounting is fed back to the model gateway and the coordination layer.
 
\emph{Assurance plane.} Spanning all layers, the assurance plane keeps humans in the loop: it enforces policies, checks messages against their contracts, monitors run-time behavior, escalates to human operators whenever a contract or policy is violated, at any level, and maintains an audit trail \R{(R4)}.
 
\textbf{Operation Workflow}
Fig.~\ref{fig:arch} numbers the steps through which a request traverses the architecture. At design time, agents and groups are specified (1), contracts and policies declared (2), and evaluation suites run in the sandbox (3): only validated bundles are onboarded (4). At run time, an operator issues an intent and policies (5). The coordinating agent of the outermost group decomposes the intent into tasks for sub-groups (6), which receive them as typed A2A messages checked against their contracts. Each agent retrieves context and queries the model gateway (8), which selects a model size and token budget for the generation, compatible with the latency of the hosting control loop  (9). The runtime places the workload on a suitable node and accounts its cost (10). Actions reach the network through MCP tools after a policy check, or are escalated to the operator for approval (11). Telemetry triggers revision or replanning inside the originating group when behavior deviates (12). Each group reports one decision with confidence and justification (13), and the coordinating agent reports the outcome to the operator (14). The assurance plane acts on most steps: it enforces policies and contracts, monitors invariants, and logs actions together with the messages that led to them. Operators are nodes of the network: they supervise by exception, receiving decisions rather than transcripts.


\begin{table}[t]
\caption{Coverage of requirements R1--R5 by existing approaches and by the proposed architecture (\hbfull~addressed, \hbhalf~partially addressed, \hbnone~not addressed).}
\label{tab:positioning}
\centering
\footnotesize
\setlength{\tabcolsep}{3pt}
\renewcommand{\arraystretch}{1.25}
\begin{tabular}{@{}>{\raggedright\arraybackslash}p{3.15cm}cccc@{}}
\toprule
Requirement & \makecell{Dev.\\frame-\\works$^{a}$} & \makecell{Cloud\\agent\\platf.$^{b}$} & \makecell{O-RAN,\\ZSM} & \makecell{This\\work} \\
\midrule
Interactions bounded by the loop period (R1) & \hbnone & \hbnone & \hbhalf & \hbfull \\
Model choice per agent and request (R2) & \hbhalf & \hbfull & \hbnone & \hbfull \\
Group size and message budgets (R3) & \hbhalf & \hbhalf & \hbnone & \hbfull \\
Placement across edge and cloud (R1, R2) & \hbnone & \hbhalf & \hbfull & \hbfull \\
Token, compute and energy accounting per agent (R3) & \hbhalf & \hbhalf & \hbnone & \hbfull \\
Contracts, policies, audit trail, and escalation (R4) & \hbnone & \hbhalf & \hbhalf & \hbfull \\
Standard interfaces and information models (R5) & \hbnone & \hbnone & \hbfull & \hbfull \\
\bottomrule
\end{tabular}

\vspace{2pt}
\parbox{\columnwidth}{\scriptsize $^{a}$E.g., AutoGen, LangGraph, CrewAI. $^{b}$E.g., Google Agent Development Kit, AWS Bedrock AgentCore. Assessment based on public documentation at the time of writing.}
\end{table}

\textbf{Positioning} Table~\ref{tab:positioning} compares the architecture with existing approaches. Developer frameworks and managed cloud agent platforms offer flexible composition and model selection, but they treat group size, message volume, and placement as application-level concerns. O-RAN and ETSI ZSM, on the other hand, provide timescales, placement, and management domains, but they do not model agent internals or the cost of inter-agent communication. In an O-RAN deployment, agent groups can be packaged as rApps in the non-real-time RIC, with the model gateway and the runtime provided by the SMO, in accordance with architectures analyzed to integrate machine learning in the O-RAN framework. In ZSM, each management domain can host its own group, coordinated by an end-to-end group. The proposed architecture combines both perspectives and renders the three sizing decisions, namely model size, group size, and communication volume, measurable and controllable. 

\section{Why, What, and How Agents Should Communicate}\label{sec:guidelines}
\textbf{Data and metrics.} We analyzed a corpus of multi-agent runs collected with the experimental harness of~\cite{bertalanic2026ringelmann}. Sixteen open-weight models with 3 to 72 billion parameters solved 4,725 items from five reasoning benchmarks: arithmetic word problems (GSM8K, GSM-Hard), competition mathematics (MATH-500), and multiple-choice questions on knowledge and science (a hard subset of MMLU, ARC). Teams comprised 1 to 30 agents and each agent first answered independently. In two subsequent revision rounds, each agent received a 120-token excerpt of every other member's previous response, beginning with its answer, and could revise its own answer. Every answer produced in any round counts as one agent response. For the 14 smaller models, every configuration was repeated three times, whereas Llama-3.3-70B and Qwen2.5-72B were run once on a subset of the items. \emph{Accuracy} is the fraction of items for which the team answer, the plurality of the final answers, matches the reference and differences are reported in percentage points (pp). \emph{Communication volume} is the number of input tokens processed per item, summed over agents and rounds, since processing of received context dominates the energy consumption in multi-agent interactions~\cite{fortuna2026where}. \emph{Compute} is estimated as twice the number of active model parameters per processed token, and \emph{energy per correct answer} as the energy consumed over all items divided by the number of correctly answered items. Because agents stated their answer before a brief rationale, absolute accuracies are below published leaderboard values. We therefore interpret differences between configurations and compare models only within a family. The same traces underlie the energy and memory characterization in~\cite{fortuna2026where}, whereas the present analysis concerns accuracy. In Steiner's taxonomy~\cite{steiner1972group}, the benchmarks are unitary disjunctive tasks: they cannot be divided among members, and a team succeeds if at least one member finds the correct answer and the team recognizes it. Although they are not network-management tasks, they serve as proxies for the reasoning steps that network agents perform, while Section~\ref{sec:case} tests the guidelines on network-configuration tasks. Throughout the paper, \emph{team} denotes an experimental configuration and \emph{group} the corresponding architectural construct.

\subsection{Why to Communicate}

\textbf{G1: communicate to revise, not to replicate.} As shown in~\cite{bertalanic2026ringelmann}, majority voting yields no measurable gain over independent agents: averaged over 11 models and five benchmarks, a single agent answers 42.4\% of the items correctly, and the plurality answer of 5 and 30 independent agents yield 42.5\% and 42.6\%, respectively. Five agents that exchange answers in two revision rounds reach 54.5\%. In Steiner's terms, plurality voting cannot recognize a correct minority answer and therefore fails to realize the disjunctive potential of the team, whereas revision, in which agents inspect one another's answers and reasoning, partially provides this recognition. Part of the gain may also stem from a second reasoning pass, since agents stated an answer before reasoning. In either case, the design lever is the exchange protocol rather than the number of agents: the coordination layer fixes it per group as revise or partition. Moreover, agents instantiated from the same model exhibit correlated errors, which is consistent with the observation that homogeneous LLM teams reach a higher performance ceiling compared to heterogeneous teams.

\begin{figure}[t]
\centering
\includegraphics[width=\columnwidth]{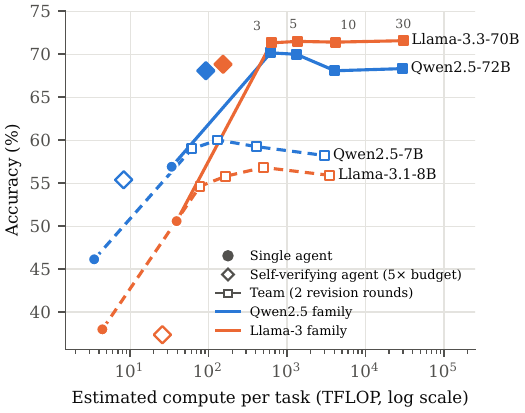}
\caption{Model size versus team size: trade-off between accuracy and compute. Means over four benchmarks on the 1,200 items completed by every configuration.}
\label{fig:scaleup}
\end{figure}

\textbf{G2: extend the budget of one agent before adding agents.} A single agent instructed to verify its answer, with a fivefold output budget, comes within 4.6~pp of a five-agent team, or exceeds it, for seven of the eight models of the Qwen2.5, Qwen3, and Llama-3 families, while requiring only 6--11\% of its compute of the compute (Fig.~\ref{fig:scaleup}; e.g., Qwen3-8B: 71.0\% versus 62.1\%). The exception is Llama-3.1-8B, which gains 17.8~pp from a team and nothing from self-verification. This agrees with the finding that additional test-time compute for a single model can substitute for a larger model~\cite{snell2025testtime}, and with measurements on a Kubernetes incident-remediation benchmark aligned with ETSI ZSM, on which multi-agent topologies consumed 4 to 24 times as much energy as a single agent without consistently resolving more incidents~\cite{fortuna2026where}. Communication is therefore warranted only when it adds value beyond self-verification: the model gateway should first extend the token budget of an agent and only then form a team or, where the nodes can host it, invoke a larger model, while learning for each model which step is cost-effective.

\textbf{G3: Optimize communication topologies for energy per correct answer.} The energy cost of a message falls where it is processed, not where it is transmitted: processing received messages accounts for
23--33\% of the energy of a 5 agent's team, rising to 70--77\% at 30 agents, whereas transmission accounts for less than 0.25\% (Fig.~\ref{fig:energy}: Call-energy model of~\cite{fortuna2026where}). Five-agent teams therefore consume 17--23 times more energy per correct answer than a single agent despite improving accuracy (40.5\% to 53.6\% for Qwen2.5-7B; 32.5\% to 50.2\%for Llama-3.1-8B), and teams of 30 incur 248--441 times the energy at lower accuracy than teams of five. The topology is the lever: hierarchical groups of five reduce energy per correct answer by 37--46\% compared with a flat team of 15, and self-verification reduces it 7.5-fold for Qwen2.5-7B at a 3.5~pp accuracy cost but increases it tenfold for Llama-3.1-8B. The agent services therefore meter tokens and energy per agent and per group and feed them back to the model gateway and the coordination layer, which set generation budgets and group size accordingly. Co-locating the members of a group on one serving instance batches their generations, which preserves these trends under batch-size variations.

\subsection{What to Communicate}

\begin{figure}[t]
\centering
\includegraphics[width=\columnwidth]{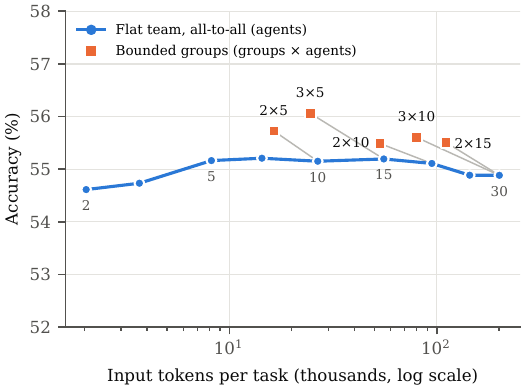}
\caption{Effect of bounding group size on accuracy and communication volume (G4, G5). Means over 52 model-benchmark combinations: gray lines join equal-size configurations.}
\label{fig:bounded}
\end{figure}

\textbf{G4: pass decisions upward, not transcripts.} To test whether a parent i.e., the coordinating agent of the enclosing group, requires more than the decisions of its sub-groups, we composed two-level configurations from independent repetitions: several groups, each of a few agents, revise internally as described above, and a parent adopts the majority of the group answers, reverting to the majority over all final answers in case of a tie. The composition is justified because agents from different repetitions agree with one another as often as members of the same team before discussion, which is consistent with statistically independent repetitions. Three groups of five agents are 0.9~pp more accurate than a flat team of 15 (95\% confidence interval 0.5--1.4~pp over 55 model--benchmark combinations from 11 models) while reducing input tokens by a median factor of 2.4 (Fig.~\ref{fig:bounded}). Across five partitionings, the bounded configuration matches or exceeds the flat team of equal size in 74--84\% of the combinations, with input tokens reduced by factors of 1.7--2.6. The parent in this composition only votes: an LLM-based parent that reads the group summaries would incur an additional, albeit small, cost. For messages between agents, increments and summaries are likewise preferable to transcripts, which are 6.5 times larger for a four-agent workflow with three rounds~\cite{fortuna2026where}.

\subsection{How to Communicate}

\textbf{G5: bound groups to three to five agents, and nest them.} Averaged over 11 models, accuracy increases from two to five agents and then remains constant or declines, whereas input tokens grow from 8,200 per task with 5 agents to 200,700 with 30, a 24-fold increase accompanied by a decrease of $-0.3$~pp in accuracy (Fig.~\ref{fig:bounded}). This saturation is the counterpart of the Ringelmann effect in human groups~\cite{ingham1974ringelmann} and agrees with the saturating effective team size reported for LLM teams~\cite{bertalanic2026ringelmann}. The coordination layer should therefore cap group size at three to five agents and cover larger problems by nesting groups (G4), as human organizations do.

\textbf{G6: scale out small models.} As shown in Fig.~\ref{fig:scaleup}, five small Llama-3.1-8B agents (55.8\%) outperform a single large Llama-3.3-70B (50.6\%), and five small Qwen2.5-7B agents (60.0\%) a single large Qwen2.5-72B (56.9\%), at the cost of 4.2 and 3.9 times the compute per task. The highest accuracy is attained by teams of large models (71.5\% for five Llama-3.3-70B agents). The model gateway should therefore substitute an agent team of small models for a large model except at sites that cannot host the latter, and account for a compute premium of at least fourfold.

\begin{figure}[t]
\centering
\includegraphics[width=\columnwidth]{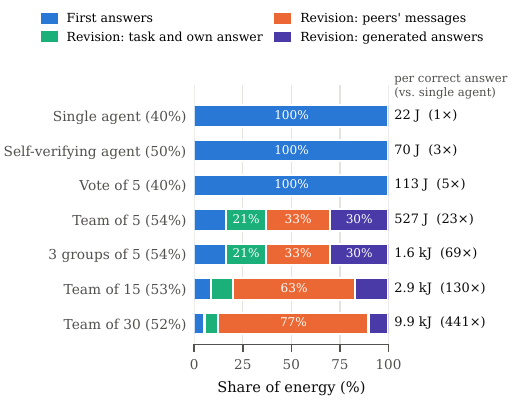}
\caption{Origin of the energy overhead in multi-agent teams. Estimated with the calibrated model of~\cite{fortuna2026where}, decode batch of 64.}
\label{fig:energy}
\end{figure}
\section{Validation on Network Configuration Tasks}
\label{sec:case}

In this section, we test whether the guidelines of Section~\ref{sec:guidelines}, derived on general reasoning benchmarks, also hold on a network tasks, using NetConfEval~\cite{wang2024netconfeval} with the open harness of~\cite{netopsai2026}. The following two subsets match Steiner's task types. \emph{Conflict detection} is unitary; since a conflict may involve any subset of requirements, its score is the F1 of the conflict class. \emph{Specification translation} is divisible; since requirements can be translated independently, its score is the fraction of correctly specified requirements. 

Tasks range from 1 to 297 requirements of one to three policy types. All agents use the same model, Qwen3-4B (small enough for edge accelerators) or, to test model dependence, Olmo-3-7B, served with vLLM on one NVIDIA L40S GPU with disabled reasoning. Every configuration covers the entire dataset and is repeated five times (conflict detection) or three times (specification translation). The baseline consists of one worker plus a manager, which adopts the majority verdict (conflict detection) or fuses the partial specifications (specification translation); multi-agent configurations add workers. \emph{Energy per task} is the GPU board energy consumption reported by NVIDIA Management Library (NVML) for all agents of a task, including static power and batching.

\begin{figure}[t]
\centering
\includegraphics[width=\columnwidth]{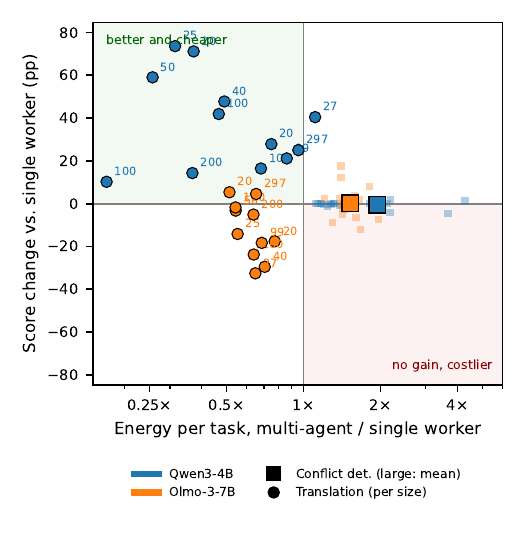}
\caption{Effect of multi-agent configurations relative to a single worker with a manager, per task. Horizontal axis: energy consumption per task, multi-agent over single worker; vertical axis: score change in percentage points. Circles: specification translation, labelled with the number of requirements (P2); squares: conflict detection with five workers, large square is the mean (P1). Blue: Qwen3-4B; orange: Olmo-3-7B, both on a single NVIDIA L40S GPU.}
\label{fig:case}
\end{figure}

Each task type yields one falsifiable prediction. \emph{P1} (from G1 and G2): replicating a worker without exchange does not improve a unitary task; it is refuted if the mean F1 gain of five workers over one exceeds the run-to-run difference of single-worker runs (0.015). \emph{P2} (from G4 and G5): partitioning a divisible task into bounded sub-tasks improves accuracy without increasing energy consumption; it is refuted if, for any task, accuracy drops by more than the run-to-run variability (1.0~pp) or energy consumption increases. Figure~\ref{fig:case} shows the effect of each multi-agent configuration relative to its baseline.

\textbf{P1: replication does not pay off (G1, G2).} Over 18 task configurations, five workers do not improve conflict detection: F1 changes from 0.776 to 0.771 for Qwen3-4B and from 0.737 to 0.739 for Olmo-3-7B, both below the 0.015 threshold, so P1 is not refuted. Energy per task nevertheless rises from 359 to 696~J (1.9$\times$, up to 4.3$\times$) and from 650 to 989~J (1.5$\times$), less than the 3.2- to 4.9-fold growth in processed tokens because the workers are decoded concurrently in one batch~\cite{fortuna2026where}. This supports G1: agents should communicate to revise rather than replicate, since identical agents share errors and add cost without information. It also supports G2 indirectly, since adding workers is the expensive option and should follow cheaper ones, and it confirms G3, which asks to judge topologies by energy consumption and not by accuracy alone.

\textbf{P2: partitioning saves energy; its accuracy gain is model-dependent (G3--G5).} Each worker handles five to ten requirements, bounding its sub-task as G5 prescribes, and passes a compact partial specification, not a transcript, to the manager as G4 prescribes. For Qwen3-4B, accuracy rises in all 12 applicable tasks, by 9.8 to 73.6~pp, and energy falls to 0.25--0.74 of the baseline (accuracy 20.6\% to 57.7\%; 15.9 to 6.7~kJ), so P2 is not refuted. For Olmo-3-7B, energy again falls in all 11 tasks, to 0.51--0.77 (14.0 to 8.6~kJ), although 2.3$\times$ more input and 1.4$\times$ more output tokens are processed; accuracy, however, falls from 27.0\% to 14.6\%, increasing in only 2 tasks and decreasing by more than 1.0~pp in 9, by up to 32.6~pp, so P2 is refuted for this model. For both models, accuracy stays low (10--35\% and at most 8.3\%, respectively) when 100 or more requirements are spread over 20 or more workers feeding a single manager, which shows that the fan-in of an aggregating agent must also be bounded (G5).

\textbf{What guidelines the evidence supports.} The measurements support G1 and the energy side of G3, and, within the tested range, the bounded fan-in of G5. They qualify the accuracy claim of G4 and G5: partitioning reliably saves energy, but its accuracy benefit held for one of two models and must be validated per model. They do not test the nesting of G5, as specification translation teams are flat with up to 33 workers: the exchange of revisions in G1, self-verification in G2 or G6. In terms of Section~II, they support R2 and R3, whereas R1, R4, and R5 are addressed by design only. These results come from two models of 4 and 7 billion parameters on one GPU type; nested groups of three to five workers with sub-managers, larger models, other accelerators, and closed-loop RAN control remain to be evaluated.

\section{Open Challenges}

\textbf{Semantic compression of inter-agent messages.} Processing received messages dominates energy consumption (G3), and decisions should travel upward instead of transcripts (G4), but what a typed summary must contain for the parent to decide correctly is unknown. This is a semantic communication problem and a natural objective for intellicise networking.

\textbf{Diversity as a managed resource.} Agents from the same model share errors, so replication adds little (G1). Mixing models, prompts or knowledge sources may decorrelate errors but complicates placement and accounting.

\textbf{Guarantees for stochastic agents.} Contracts on messages can be verified deterministically at group boundaries, but behavior within a group is stochastic. Since group decisions are the unit of trust (G4), statistical conformance checks that compose across nested groups (G5) are required

\textbf{Accountability for group decisions.} Passing summaries instead of transcripts (G4) hides the exchanges behind a decision. When a harmful action results from an interaction among several agents, possibly from different vendors, the attribution of responsibility to an agent, a model, or an operator is unclear. Audit trails must therefore record not only actions but also the messages that led to them, in a form usable by regulators and operators~\cite{euaiact2024}.

\textbf{Cost-aware benchmarks.} Most agent benchmarks report accuracy only; the energy consumption measurements in Section~\ref{sec:case} and in~\cite{fortuna2026where} are first steps beyond this practice. Network operations require benchmarks that additionally report latency, message volume, and measured energy on network tasks, so that the trade-offs in Figs.~\ref{fig:scaleup}--\ref{fig:case} can be established in the operational setting.

\section{Conclusion}

LLM-based multi-agent systems are becoming part of network operations and introduce a new class of traffic: inter-agent messages that each recipient must process with a computationally expensive model. Drawing on the organization of human groups, we proposed a reference architecture of nested agent groups in which model size, group size, and communication volume are explicit design decisions, and derived guidelines on why, what, and how agents should communicate from more than 61 million agent responses. The analysis shows that agents should communicate to revise rather than to replicate, and only when exchange adds value beyond an extended budget of a single agent; they should pass decisions rather than transcripts; and they should be organized in nested groups of three to five agents, with teams of small models used only where large models cannot be hosted. Measurements on network-configuration tasks confirm that replication without exchange increases energy consumption without improving performance, whereas partitioning divisible tasks across bounded workers improves accuracy at half the energy cost. Extending these measurements to larger models, further accelerators, latency, and closed-loop RAN control constitutes the next step.

\section*{Acknowledgment}

This work has received funding from the Slovenian Research Agency (grant P2-0016) and the European Union’s Horizon Europe research and innovation programme under the Marie Sk\l{}odowska-Curie Doctoral Network GENOME (No. 101226860), 6G-OPTICON project (No. 101292327) and PID2024-160874OB-I00 (6G-TENET) funded by MCIN/AEI/10.13039/501100011033 and by ERDF, EU.

\section*{AI Tool Usage}
Claude Sonnet 5.5 (Anthropic) was used as a writing and plotting assistant: for grammar correction, for rephrasing parts of the text, and and help with figures. All AI-assisted text and figures were reviewed and revised by the authors, who also verified all numbers against the raw evaluation results and all references against their sources.

\bibliographystyle{IEEEtran}
\bibliography{references}

\textbf{Carolina Fortuna}
is a Senior Research Fellow at the Jo\v{z}ef Stefan Institute (JSI), Ljubljana, Slovenia, working on AI for wireless networks.

\textbf{Ibrahim Azouze}
 PhD researcher in Information and Communication Technologies at the Jo\v{z}ef Stefan Institute Focusing on AI-driven network orchestration and intelligent communication systems.

 \textbf{Mihael Mohor\v{c}i\v{c}}
currently the Head of the Department of Communication
Systems and a Scientific Counselor with Jo\v{z}ef Stefan Institute, as well as aFull Professor at Joˇ zef Stefan International Postgraduate School.

\textbf{Christos Tranoris}
holds a PhD from the University of Patras (2006). He is a Researcher at NetonomIQ working on 5G/6G and Network as a Service enhanced by agentic AI.

\textbf{Josep Mangues-Bafalluy}
holds a PhD from the Universitat Polit\`ecnica de Catalunya (UPC) (2003). He is Research Director and Head of the SaS research unit at CTTC.

\textbf{Katerina Koutlia}
holds a PhD from the Universitat Polit\`ecnica de Catalunya (UPC) (2016). She is a Researcher in the OpenSim research unit at CTTC.

\textbf{Bla\v{z} Bertalani\v{c}}
holds a PhD from the University of Ljubljana (2024). He is a Researcher at JSI working on machine learning and AI algorithms for smart infrastructure.

\end{document}